\documentclass{article}

\PassOptionsToPackage{numbers}{natbib}
\usepackage[dblblindworkshop, final]{neurips_2026}
\workshoptitle{AI for Chip Design}

\usepackage[utf8]{inputenc} 
\usepackage[T1]{fontenc}    
\usepackage{url}            
\usepackage{microtype}      
\usepackage{graphicx}
\usepackage{booktabs}
\usepackage{multirow}
\usepackage{amsmath}
\usepackage{amssymb}
\usepackage{subcaption}
\usepackage{float}
\usepackage{xspace}
\usepackage{enumitem}
\usepackage[hidelinks]{hyperref}
\usepackage{xcolor}
\usepackage{colortbl}   

\newcommand{\adp}{\textsf{adp}\xspace}
\newcommand{\arp}{\textsf{arp}\xspace}
\newcommand{\earp}{\textsf{earp}\xspace}
\newcommand{\marp}{\textsf{marp}\xspace}

\title{Beyond Equivalence: Task-Level Verification Unlocks Architectural Optimizations by LLM Agents}
\author{Felix Arnold, Ryan Amaudruz, Renzo Andri, Lukas Cavigelli \\
  Computing Systems Lab, Huawei \\
  Switzerland}

\begin{document}
\maketitle

\begin{abstract}
Automated RTL optimization is conventionally verified by \emph{logical equivalence}.
The optimized design must reproduce the reference's cycle-by-cycle I/O behavior, which fixes the schedule and the memory access pattern.
We relax the verification contract to the \emph{task level}, where the only requirement is correctness of the output data for given input data, leaving the cycle schedule, memory access order, and internal architecture free.
On six benchmarks ranging from matrix multiplication to a RISC-V ALU, an LLM optimization agent improves the baseline RTL design under both formulations. As objectives we use cycle-aware cost metrics on a fixed workload: the area--runtime product and its energy-weighted extension.
Equivalence-constrained optimization reduces the area--runtime product by up to 62\%, while task-level freedom reaches up to 82\%.
However, the winning design may consume more energy than the baseline. On matrix multiplication, where this occurs, we show that energy-directed optimization yields leaner designs that use 28\% less energy than the baseline at competitive area--runtime product.
A further analysis on the matrix multiplication benchmark weights the cost by data-movement count and shows that an exponent on the movement term acts as a dial over the accelerator design space, steering the optimal architecture from a single multiplier through operand-reuse tiles to a fully buffered parallel array.
\end{abstract}

\section{Introduction}

A new kind of optimizer for digital hardware has emerged:
large language model (LLM) agents that iteratively rewrite RTL, guided by synthesis and simulation feedback~\cite{chipchat,verilogeval, chang2023chipgpt}. Unlike classical logic synthesis, such agents can restructure a design at the \emph{architectural} level. This includes overlapping execution phases, changing operation latency, replacing datapath structures, altering parallelism, and reorganizing operand storage and access. Which transformations are admissible depends on the verification contract.

RTL optimizations are commonly verified against a reference implementation using logical equivalence checking (LEC), making the reference the specification. LEC comes in two forms.
Sequential equivalence checking (SEC) proves identical cycle-by-cycle behavior at the I/O boundary while internal state may be re-encoded or retimed.
Combinational equivalence checking (CEC), the computationally cheaper form, additionally requires a one-to-one correspondence of registers and proves the combinational logic between corresponding registers and I/Os equivalent.
Either contract can be checked formally, typically using SAT solvers, or by simulation against the reference, the latter giving no guarantee beyond the simulated stimuli.
Our \emph{equivalence track} baseline uses this SEC-like contract, enforced by trace simulation over a finite workload.

This SEC choice is conservative as it fixes the schedule and excludes transformations that alter latency or access patterns.
Across the six designs we study, the gains available from such schedule changes are real and substantial, yet they are systematically underexplored.
Optimizers, both human and agentic, are almost always checked against logical equivalence contracts that pin the reference implementation's cycle-accurate behavior.

Many hardware blocks have a natural, more flexible \emph{task-level} specification: given input data, produce the corresponding output data while respecting the interface protocol.
For example, a matrix multiplier must write $C=A\cdot B$ to the output memory, an IDCT must produce the correct output pixels, and an ALU must produce the ISA-specified result according to its handshake protocol.
When the testbench checks functional data correctness rather than cycle-by-cycle behavior, the schedule becomes unconstrained, enabling a broader range of architectural transformations.

This work quantifies the value of that additional freedom. Our contributions are:
\begin{itemize}

  \item A benchmark methodology for comparing verification contracts: six tasks with golden test vectors and correct starting designs, primarily derived from popular open-source implementations~\cite{logikbench,corejpeg,cv32e40p}.
  Each benchmark has an \emph{equivalence track}, where the agent must preserve the starting design's I/O behavior as enforced by an auto-generated trace-checking testbench, and a \emph{task-level track}, where only the data-level specification is enforced.
  
  \item Runtime-aware cost metrics for sequential, variable-latency designs: area-runtime product $\arp=\text{area}\times\text{runtime}$; an energy-weighted variant \earp, using gate-level energy measurements; and a movement-weighted variant, \marp, for analyzing data movement (Section~\ref{sec:metrics}).

  \item An empirical comparison of the two verification contracts: task-level verification substantially reduces \arp and \earp compared with equivalence-constrained optimization.
  

  \item An energy study: optimizing \arp does not always reduce energy, and adding measured energy to the objective steers the agent toward energy-efficient designs, for MatMul from replicated parallel hardware to lean, low-switching designs (Section~\ref{sec:energyruns}).
  
  \item An architectural analysis of matrix multiplication: increasing the cost assigned to data movement moves the optimal architecture through the classical accelerator design space, from a single MAC, through operand-reuse tiles, to a fully buffered parallel array (Section~\ref{sec:kdial}).

  \item An open-source release of the six benchmarks with both verification tracks, their golden vectors and independent validation testbenches, and the analysis scripts, at \mbox{\url{https://github.com/huawei-csl/task-level-optimization}}.

\end{itemize}

\section{Related Work}
\label{sec:related_works}

\paragraph{LLM-based RTL generation and optimization.}
Recent work has established LLMs as capable hardware-design assistants.
Chip-Chat~\cite{chipchat} demonstrated interactive LLM-assisted processor design, while RTLLM~\cite{rtllm} and VerilogEval~\cite{verilogeval} introduced benchmarks for LLM-generated RTL with automated functional tests.
Subsequent work extended this from generation to iterative optimization.
Autochip uses compiler and simulation feedback to refine generated RTL~\cite{autochip}, while others use synthesis-derived PPA feedback to optimize RTL~\cite{alpha_rtl,revolution,symrtlo}.
More recently, LLM-based approaches have explored architectural transformations, including optimization under sequential equivalence~\cite{drrtl}, changes in pipeline depth~\cite{bridgingmile}, and pipelining with clock gating~\cite{codmas}.
These remain logic-equivalence-preserving, whereas we relax the contract to task-level correctness.

\paragraph{Equivalence-based verification.}
Formal equivalence checking provides a mechanism for verifying that an implementation preserves the behavior of a reference design~\cite{perry2005applied,molitor2004equivalence}, with combinational~\cite{cuts_heaps} and sequential formulations~\cite{van2000sequential} supporting different classes of design transformations. Open-source implementations exist in Yosys and ABC~\cite{yosys,abc}.
In conventional RTL optimization, the existing implementation can therefore serve as the reference for validating transformations.

\paragraph{Architectural design-space exploration.}
Relaxing the implementation constraints imposed by cycle-level equivalence exposes architectural choices familiar from high-level synthesis and accelerator-generation systems.
HLS exposes scheduling, resource allocation, and memory organization as design choices~\cite{cong_hls}, with systems such as Dynamatic demonstrating the benefits of schedule exploration~\cite{dynamatic}.
Like HLS, our task-level contract permits schedule changes, but HLS derives RTL from a C/C++ specification under scheduler control, whereas our LLM agent rewrites existing hand-written RTL without a separate C/C++ specification serving as the optimization reference.
Pre-RTL exploration systems such as Aladdin~\cite{aladdin} similarly evaluate large spaces of accelerator organizations, including different resource and memory configurations.
Gemmini~\cite{gemmini} provides a complementary example of a parameterized accelerator generator whose architectural parameters expose trade-offs among parallelism, data reuse, and on-chip storage.
Our approach differs in that the architectural space is not explicitly parameterized but emerges from unconstrained RTL rewriting.


\section{Cost metrics for schedule-free optimization}
\label{sec:metrics}

Classical synthesis metrics such as area, critical-path period, and their product are insufficient once the optimizer may change the schedule.
A design that finishes the workload in half the cycles while keeping the same area and clock period would be scored identically under area$\times$period, despite having lower workload runtime.
We therefore evaluate designs on a \emph{fixed workload}---the benchmark's full test-vector set---and define
\begin{gather}
  \text{runtime} = \text{cycles} \times \text{period}, \\
  \arp = \text{area} \times \text{runtime}
       = \text{area} \times \text{cycles} \times \text{period}
       = \adp \times \text{cycles},
\end{gather}
where $\text{cycles}$ is the testbench-counted cycle total for the workload and period is the achieved clock period, determined by the design's worst (critical) timing path in static timing analysis.
Here, $\adp = \text{area} \times \text{period}$ is the conventional area--delay product.
Under the equivalence contract the cycle count is fixed by the reference trace, so optimizing \arp reduces to optimizing \adp.
For a fixed workload, $1/\text{runtime}$ is its completion rate, making \arp proportional to the \textbf{area per throughput}.
The metric also remains invariant under the trivial serialization trade-off (halve the datapath area, double the cycles) and thus measures genuine improvement.

For the energy dimension, we measure the circuit energy over the same fixed workload.
The synthesized netlist is simulated at the gate level over the full test-vector set, switching activity is annotated for power analysis, and the standard-cell library power tables yield
\begin{equation}
  \text{energy} = E_{\text{dyn}} + P_{\text{leak}} \times \text{runtime},
  \label{eq:energy}
\end{equation}
where $E_{\text{dyn}}$ comprises the internal energy and the switching energy derived from the annotated toggling activity.
The energy-weighted metric, in the tradition of the energy--delay product~\cite{gonzalez_horowitz}, is
\begin{equation}
  \earp_\alpha = \text{energy}^{\,\alpha} \times \arp .
\end{equation}
For \emph{data-movement} analysis we additionally track memory-port traffic, $\text{movements}=\text{reads}+\text{writes}$, counted by the testbench, and define the movement-weighted variant
\begin{equation}
  \marp_\alpha = \text{movements}^{\,\alpha} \times \arp .
\end{equation}

This is the in-loop proxy used for the reuse experiments of Section~\ref{sec:kdial}: increasing the movement exponent rewards architectures that increase on-chip data reuse. 

Both weighted metrics use an exponent $\alpha$ because the relative importance of energy or memory traffic versus area--runtime depends on the surrounding system.
Varying an exponent changes the relative importance between metrics.
We write \earp and \marp for the default $\alpha=1$, and Section~\ref{sec:kdial} sweeps the movement exponent.

\section{Methodology}
\label{sec:method}

\begin{figure}[t]
  \centering
  \includegraphics[width=\linewidth]{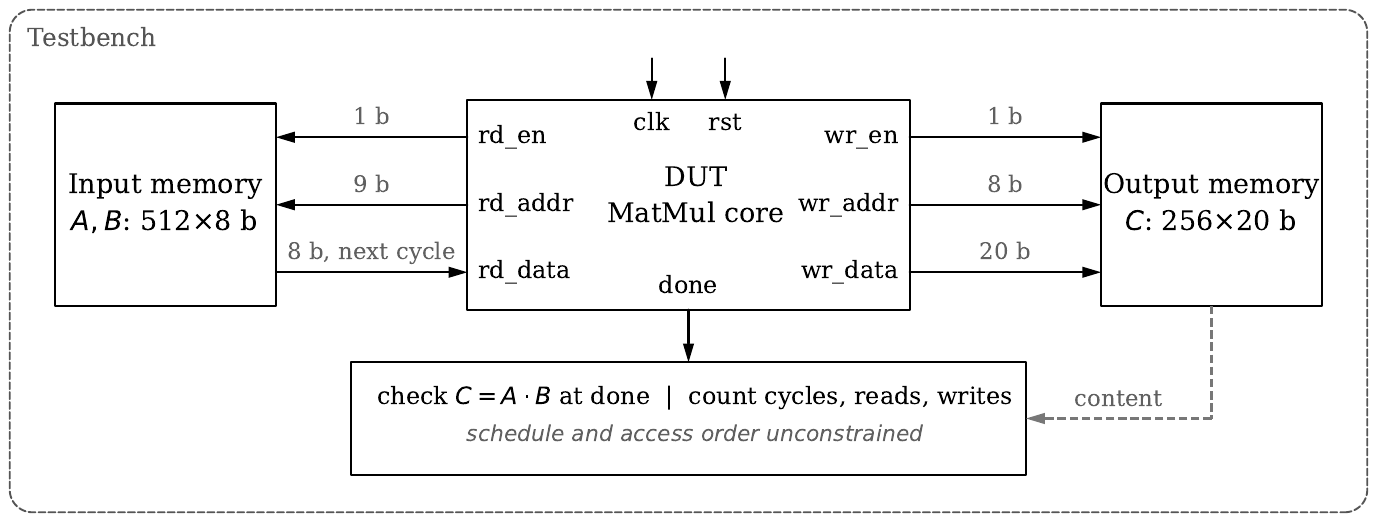}
  \caption{The task-level data interface, shown for MatMul. The testbench owns both memories and
  compares the output memory against the golden result when the design raises \texttt{done},
  leaving access order and cycle schedule free.}
  \label{fig:interface}
\end{figure}

\paragraph{Benchmarks.} Each benchmark (Table~\ref{tab:benchmarks}) provides input stimuli and expected output responses (golden outputs), a functionally correct starting design, and separate self-checking testbenches for the equivalence and task-level tracks.
The equivalence testbench checks the design's I/O behavior cycle by cycle against the starting design, while the task-level testbench checks only the output data when the design asserts \texttt{done}.
Five starting designs are derived from external RTL code~\cite{logikbench,corejpeg,cv32e40p,gautschi2017near}, recast as needed for the study's task size and interface.
All starting designs are written in Spire~\cite{spirehdl, rtlscout}, a Python-embedded HDL that generates Verilog, and the agent edits the Spire source.
Appendix~\ref{sec:apx-verilog} repeats the \arp experiment with Verilog, showing that the choice of RTL representation does not affect the comparison between the verification contracts.
Section~\ref{sec:upstream-measured} details these recasts and compares them with the measured upstream implementations.
Five benchmarks use a common memory-port interface (Figure~\ref{fig:interface}): the testbench owns the input and output memories, while the design chooses when and in what order to read operands and write results through a 1R/1W port.
The ALU instead retains a request/response interface with a per-operation ready handshake.
For MatMul, golden outputs are computed directly from the matrix-product specification.
For the other five benchmarks, golden outputs are generated from the upstream RTL.
The workloads include directed corner cases, and two are shaped deliberately: the OFDM receiver is driven through a seeded channel model in the testbench, and the ALU workload is division-heavy by construction ($15\%$ of operations are div/rem).

\begin{table}[t]
\centering\small
\begin{tabular}{lllrrr}
\toprule
 & & & & \multicolumn{2}{c}{port bits d/a} \\
benchmark & task & test vectors & start cyc. & rd & wr \\
\midrule
MatMul $16^3$ & $C=A\cdot B$, u8$\to$u20 & 7 cases $\times$ 768 words & 87\,815 & 8/9 & 20/8 \\
jpeg idct-2d~\cite{corejpeg} & bit-exact 2-D JPEG IDCT & 323 blocks $\times$ 128 words & 70\,737 & 16/6 & 32/6 \\
cv32e40p alu$^{\ast}$~\cite{cv32e40p} & RISC-V ALU & 20\,000 op/result vectors & 83\,791 & \multicolumn{2}{c}{---$^{\ast}$} \\
qr $8{\times}8$~\cite{logikbench} & CORDIC Givens QR & 15 jobs $\times$ 128 words & 51\,510 & 16/6 & 16/6 \\
ofdm-32 tx~\cite{logikbench} & OFDM modulation & 21 symbols $\times$ 93 words & 3\,507 & 16/4 & 16/7 \\
ofdm-32 rx~\cite{logikbench} & OFDM demodulation & 21 symbols $\times$ 93 words & 3\,507 & 16/7 & 16/4 \\
\bottomrule
\end{tabular}
\caption{Benchmarks and their 1R/1W port widths (data/address bits).
$^{\ast}$the ALU has no memory port (request/response handshake, Section~\ref{sec:method}).}
\label{tab:benchmarks}
\end{table}

\paragraph{Task contracts.}
\begin{description}[leftmargin=0pt, labelindent=0pt, itemsep=1pt, parsep=0pt, topsep=2pt]
  \item[Equivalence.] Sequential logic equivalence to the starting design: the design must match its I/O behavior cycle by cycle. It is enforced by trace simulation against the starting design.
  \item[Task-level ALU.] The contract is request/response. Each vector is applied and held with an operation strobe.
  When \texttt{ready\_o} first rises, \texttt{result\_o} must carry the ISA-specified answer.
  Response latency may be data-dependent and is free up to a 64-cycle cap.
  \item[Task-level memory.] For the five memory-port benchmarks (Figure~\ref{fig:interface}), the output memory must contain the golden words when \texttt{done} is asserted.
  Access order, burst structure, cycle schedule, and internal architecture are free.
  Their 1R/1W ports permit one access per cycle, use registered reads and posted writes, and transfer one dataset element per data word.
\end{description}

\paragraph{Tracks.} For each benchmark, we evaluate and report the circuit metrics for three designs: 
\vspace{-2mm}
\begin{itemize}
  \setlength{\itemsep}{0pt}
  \setlength{\parskip}{1pt}
  \setlength{\topsep}{0pt}
  \item \textbf{Start}: the benchmark's starting design, measured without optimization.
  \item \textbf{Equivalence track}: starting design optimized by the agent under the equivalence contract.
  \item \textbf{Task-level track}: starting design optimized by the agent under the task-level contract.
\end{itemize}

\paragraph{Agent and evaluation.} All experiments run in the RTLScout framework~\cite{rtlscout}, which provides the agent loop, the benchmark harness, and the evaluation flow.
For each benchmark and track, we perform three independent 40-step optimization runs using a proprietary LLM. We additionally replicate the \arp experiments with the open-weights GLM~5.2 model, using five repetitions per benchmark and track.
In each step, the agent either revises the design or evaluates it, with the results guiding subsequent steps.
Evaluation is performed by RTL simulation (Verilator~\cite{verilator}) against the benchmark testbench, and the design is scored by a Yosys~\cite{yosys}/ABC~\cite{abc} + OpenROAD~\cite{openroad} flow on the ASAP7 PDK.
Each evaluation measures area (post-synthesis cell area), period (the achieved clock period determined by post-synthesis static timing analysis), and cycles (testbench-counted over the full workload), from which we compute \arp.

\paragraph{Energy measurement.} The synthesized gate-level netlist of a design is simulated over the full workload with Verilator.
Switching activity is recorded in a VCD and annotated in OpenSTA, covering all cell pins.
Dynamic energy is obtained from the annotated activity using the achieved clock period.
Leakage energy is the reported leakage power multiplied by the workload runtime.
Their sum gives the circuit energy in Eq.~\eqref{eq:energy}.
These pre-layout measurements exclude wire and clock-tree parasitics, glitch power, and the testbench-owned memories.

\paragraph{Data movement.} In the same workload simulation, the testbench counts the design's reads and writes on the memory port.
Their sum is the movement total used by \marp.

\section{Area--runtime-directed optimization}
\label{sec:results-adp}

\subsection{Optimization results for \arp}

\begin{figure}[t]
  \centering
  \begin{subfigure}{0.49\linewidth}
    \centering
    \includegraphics[width=\linewidth]{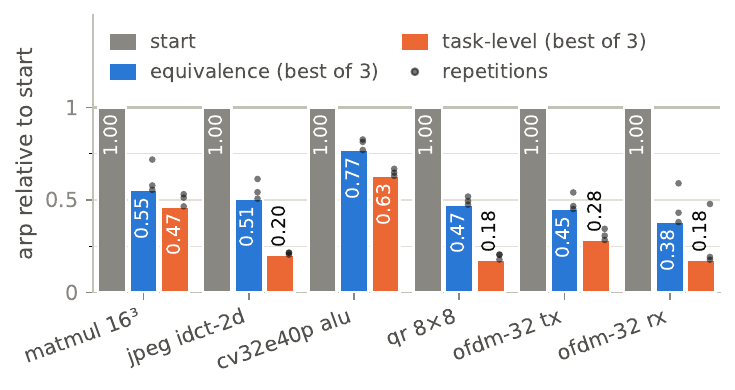}
    \caption{Proprietary model study (Table~\ref{tab:adp}).}
    \label{fig:adp-main}
  \end{subfigure}
  \hfill
  \begin{subfigure}{0.49\linewidth}
    \centering
    \includegraphics[width=\linewidth]{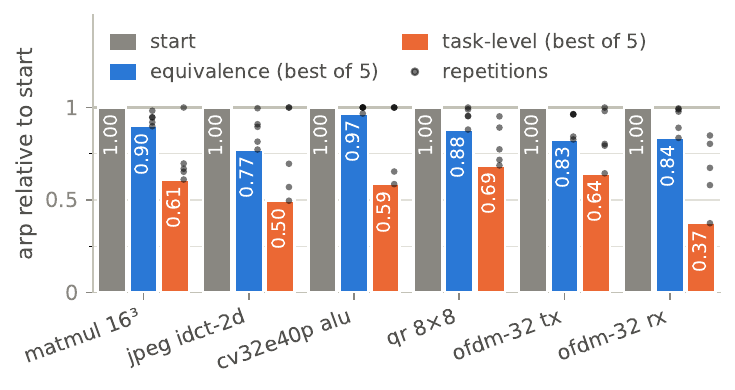}
    \caption{Open-weights model (GLM 5.2) study.}
    \label{fig:adp-glm}
  \end{subfigure}
  \caption{\arp relative to the recast starting design on a linear scale ($1.0$ = start, lower is better). Both designers achieve the lowest \arp on the task-level track for all six benchmarks.}
  \label{fig:adp}
\end{figure}

\begin{table}[t]
\centering\small
\begin{tabular}{lrrrrr}
\toprule
 & start \arp & equivalence & task-level & equiv.\ rel. & task rel. \\
\midrule
MatMul $16^3$ & $3.91{\times}10^{9\phantom{1}}$ & $2.17{\times}10^{9\phantom{1}}$ & $1.82{\times}10^{9\phantom{1}}$ & $0.55$ & $\mathbf{0.47}$ \\
jpeg idct-2d & $5.14{\times}10^{11}$ & $2.61{\times}10^{11}$ & $1.05{\times}10^{11}$ & $0.51$ & $\mathbf{0.20}$ \\
cv32e40p alu & $5.36{\times}10^{10}$ & $4.13{\times}10^{10}$ & $3.38{\times}10^{10}$ & $0.77$ & $\mathbf{0.63}$ \\
qr $8{\times}8$ & $1.60{\times}10^{11}$ & $7.57{\times}10^{10}$ & $2.84{\times}10^{10}$ & $0.47$ & $\mathbf{0.18}$ \\
ofdm-32 tx & $2.20{\times}10^{10}$ & $9.95{\times}10^{9\phantom{1}}$ & $6.26{\times}10^{9\phantom{1}}$ & $0.45$ & $\mathbf{0.28}$ \\
ofdm-32 rx & $1.92{\times}10^{10}$ & $7.29{\times}10^{9\phantom{1}}$ & $3.40{\times}10^{9\phantom{1}}$ & $0.38$ & $\mathbf{0.18}$ \\
\bottomrule
\end{tabular}

\caption{Area-Runtime-Product by track, best of three repetitions per cell. The two right columns report cost relative to the recast start ($1.0$ = start, lower is better).}
\label{tab:adp}
\end{table}

\begin{figure}[t]
  \centering
  \includegraphics[width=\linewidth]{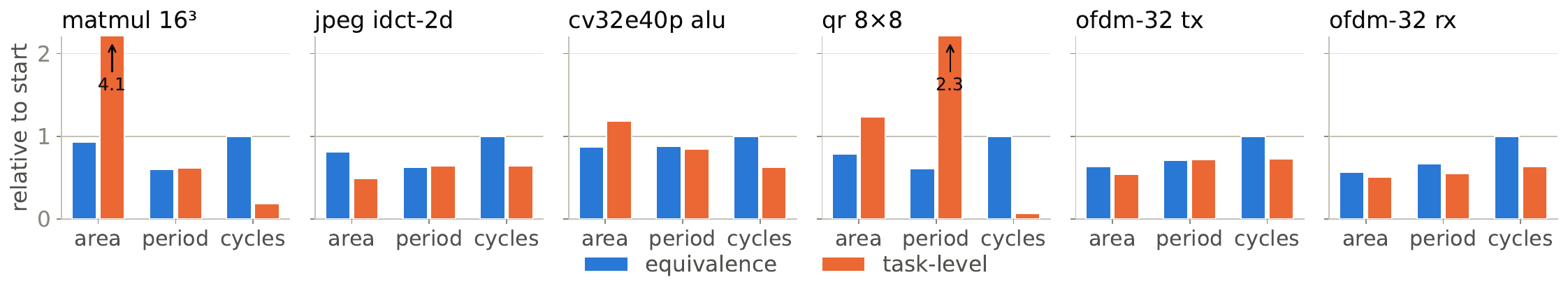}
  \caption{Decomposition of each \arp winner relative to its recast start. The three factors are area, achieved period, and workload cycles. Equivalence fixes the cycle factor at $1.0$.}
  \label{fig:decomp-adp}
\end{figure}

In the first experiment, the agent optimizes all six benchmarks with \arp as the objective under the setup of Section~\ref{sec:method}.
Each cell, a benchmark and track, is optimized in three independent runs, its repetitions.
We report the winner, the valid design with the lowest \arp across the three repetitions.
The best design of a single run is its per-run best, and the figures show the per-run bests alongside the winner.

Equivalence-constrained optimization reduces \arp for every starting design.
Task-level optimization consistently produces better results than equivalence-constrained optimization, achieving the lowest \arp on all six benchmarks (Figure~\ref{fig:adp} and Table~\ref{tab:adp}).
The additional freedom allows the task-level track to reduce workload cycles as well as area and critical-path period.
An independent replication with the open-weights GLM~5.2 model, using five repetitions per cell, reproduces this ordering on all six benchmarks (Figure~\ref{fig:adp-glm}), with smaller \arp gains than the proprietary-model runs.

Figure~\ref{fig:decomp-adp} shows that the additional gains of the task-level track come from scheduling and architectural changes.
The ofdm rx winner changes the transform architecture, the ALU winner shortens division latency, and the qr winner restructures and pipelines its CORDIC computation.
These changes improve the utilization of existing hardware while reducing workload cycles.
The equivalence winners instead rely on logic, storage, and critical-path optimizations that preserve the original schedule.

\subsection{Energy of the \arp winners}

\begin{figure}[t]
  \centering
  \begin{subfigure}{0.61\linewidth}
    \centering
    \includegraphics[width=\linewidth]{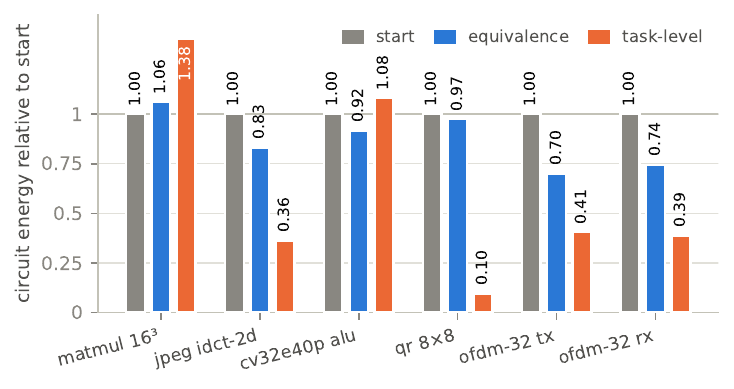}
    \caption{Proprietary-model study, all benchmarks.}
    \label{fig:energy-main}
  \end{subfigure}
  \hfill
  \begin{subfigure}{0.36\linewidth}
    \centering
    \includegraphics[width=0.9\linewidth]{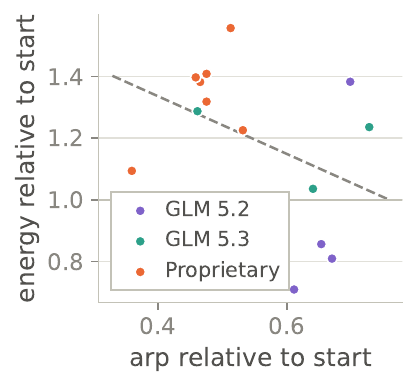}
    \caption{MatMul task-level per-run bests that improve \arp; dashed line: linear fit.}
    \label{fig:energy-matmul}
  \end{subfigure}
  \caption{Measured circuit energy of the \arp winners relative to the recast start ($1.0$ = start, lower is better).}
  \label{fig:energy}
\end{figure}

Energy is not part of the optimization objective in the above experiment.
We measure the energy of the $\arp$ winners post hoc to determine whether their $\arp$ improvements also reduce circuit energy.
Indeed, the task-level winners lower energy on four of six benchmarks (Figure~\ref{fig:energy-main}) with the MatMul and ALU winners being the exceptions. Both buy their cycle reductions with additional hardware whose extra energy per cycle outgrows the cycle savings, so energy rises while \arp falls  ($38\%$ and $8\%$ above the start energy). MatMul replicates multiply-accumulate hardware, while the ALU widens its divider to produce several quotient bits per cycle.
Four additional task-level \arp runs on MatMul, seven repetitions in total, indicate that this energy increase is systematic.
Every proprietary-model per-run best ends above the start's energy, whereas the weaker GLM per-run bests mostly stay below it (Figures~\ref{fig:energy-matmul} and~\ref{fig:energy-glm}).
To fill the gap between the two, we ran the MatMul task-level campaign once more with GLM~5.3, a stronger open-weights model.
Together, the three models make the energy--$\arp$ trade-off visible in Figure~\ref{fig:energy-matmul}: the lower the $\arp$, the higher the energy.

\subsection{Upstream RTL and the recast starting points}
\label{sec:upstream-measured}

%
Five starting designs are recasts of external RTL implementations, adapted to the study's interfaces while keeping the compute architectures intact.
Four use the flexible access-based 1R/1W port, the ALU retains its native request/response interface, and MatMul is study-built.
To check whether the recast designs are fair starting points, we measure each upstream implementation at its native interface under the study's synthesis flow and workload, and report its best \arp over a target-delay sweep (Table~\ref{tab:upstream-measured}).
The recast starts yield similar \arp to their upstream variants despite their more narrow 1R/1W interface.
The largest gap is qr.
The recast performs one CORDIC micro-rotation per cycle instead of the upstream's full-rotation combinational datapath, and this deliberate serialization raises the recast start's \arp.
Part of the remaining differences may also stem from the port to Spire itself.
For reference, Appendix~\ref{sec:apx-verilog} reports the starting points and results of Verilog recasts.

Narrowing a wide native interface makes sense as the upstream designs access their wide ports only once per case: qr reads the whole matrix in one transfer, while ofdm moves its entire symbol in a single wide word.
The recast therefore spreads a single transfer over several cycles.
The choice is realistic, since in a deployed system the operands often arrive from a bandwidth-limited memory or bus.

Despite their narrower interfaces and explicit data movement, the task-level winners achieve lower \arp than the native upstream implementations on all five externally derived benchmarks.
Thus, the improvements are not only recoveries from weak recast baselines.

\begin{table}[t]
\centering\small
\begin{tabular}{lrrrr}
\toprule
 & upstream & start & task-level & task / upstream \\
\midrule
MatMul $16^3$$^{\ast}$ & --- & $3.91{\times}10^{9\phantom{1}}$ & $1.82{\times}10^{9\phantom{1}}$ & --- \\
jpeg idct-2d & $5.12{\times}10^{11}$ & $5.14{\times}10^{11}$ & $1.05{\times}10^{11}$ & \textbf{0.21} \\
cv32e40p alu & $5.41{\times}10^{10}$ & $5.36{\times}10^{10}$ & $3.38{\times}10^{10}$ & \textbf{0.63} \\
qr $8{\times}8$ & $1.15{\times}10^{11}$ & $1.60{\times}10^{11}$ & $2.84{\times}10^{10}$ & \textbf{0.25} \\
ofdm-32 tx & $2.47{\times}10^{10}$ & $2.20{\times}10^{10}$ & $6.26{\times}10^{9\phantom{1}}$ & \textbf{0.25} \\
ofdm-32 rx & $2.03{\times}10^{10}$ & $1.92{\times}10^{10}$ & $3.40{\times}10^{9\phantom{1}}$ & \textbf{0.17} \\
\bottomrule
\end{tabular}

\caption{Measured \arp{} ($\mu m^2\cdot\text{cycles}\cdot\text{ps}$) of the upstream implementations at their native interfaces, the recast starting designs, and the task-level winners.
Each upstream value is the best point from a target-delay sweep.
The last column is relative to the upstream ($=1$, lower is better). $^{\ast}$MatMul is study-built and has no upstream implementation.}
\label{tab:upstream-measured}
\end{table}

\section{Energy-directed optimization on MatMul}
\label{sec:energyruns}

%

The \arp experiment in the previous section shows that reducing \arp does not necessarily reduce energy: on MatMul, the task-level optimization reduces \arp while increasing energy.
We therefore evaluate whether including the circuit energy in the optimization objective changes the designs found by the agent.
We repeat the MatMul experiment with $\earp_\alpha$ for $\alpha{=}1$ and $\alpha{=}2$, and with measured energy ($E$) as in-loop objective.
For each of the three objectives, we perform three equivalence-track and three task-level runs.
Every candidate is evaluated using the gate-level energy flow described in Section~\ref{sec:method}.

Table~\ref{tab:energyruns} compares the best metric values among the valid designs produced by the energy-directed runs with those from the original \arp runs.
Each cell reports the minimum with respect to the column metric over all valid designs of the optimization's three repetitions, so the table charts the extent of the design space each objective's runs explore (the values in a row may come from different designs).
The winner of each objective (all values in a row from the same design) is reported in Table~\ref{tab:energyruns-winners} in Appendix~\ref{sec:apx-reps}.
Again, the task-level runs produce better objective values than their equivalence counterparts.
Furthermore, energy-directed runs produce lower-energy designs in both tracks,  substantially so on the task-level track.

The task-level $\earp_2$ optimization produced a very strong combined result.
Its winning design (Table~\ref{tab:energyruns-winners}) combines an energy of $0.72$ relative to the start with a competitive relative \arp of $0.513$.
The design employs a single-multiplier output-stationary architecture.
Critically, the energy-directed loop led the agent to order the operand stream so that only one multiplier input changes per cycle.
This substantially reduces switching activity and contributes to the lower energy.
The energy-only task-level optimization reaches the lowest energy overall, with its winning design at $0.631$ of the starting energy, but at a relative \arp of $0.633$---well behind the $\earp_2$ design's $0.513$ (Table~\ref{tab:energyruns-winners}). Thus $\earp_2$ captures much of the energy reduction achieved by energy-only optimization while retaining a substantially better \arp.

\begin{table}[t]
\centering\small
\setlength{\tabcolsep}{4pt}%
\begin{tabular*}{\textwidth}{@{\extracolsep{\fill}}cl rrrr@{\hspace{1.2em}\extracolsep{\fill}}rrrr}
\toprule
 & & \multicolumn{4}{c}{measured} & \multicolumn{4}{c@{}}{relative to start} \\
\cmidrule(lr){3-6} \cmidrule(l){7-10}
 & optimization & area & period & cycles & energy & \arp{} & E & \earp{} & $\earp_2$ \\
\midrule
 & start & 64.2 & 693.4 & 87815 & $9.4{\times}10^{6}$ & 1.000 & 1.00 & 1.000 & 1.000 \\
\arrayrulecolor{black!30}\midrule[0.15pt]\arrayrulecolor{black}
\multirow{2}{*}{\shortstack[c]{\arp-\\directed}} & equiv-\arp{} & 59.0 & \textbf{340.8} & 87815 & $9.4{\times}10^{6}$ & 0.555 & 1.00 & 0.589 & 0.625 \\
 & task-\arp{} & 128.6 & 419.5 & 5453 & $1.1{\times}10^{7}$ & \textbf{0.466} & 1.22 & 0.643 & 0.864 \\
\arrayrulecolor{black!30}\midrule[0.15pt]\arrayrulecolor{black}
\multirow{6}{*}{\shortstack[c]{energy-\\directed}} & equiv-\earp{} & 57.8 & 399.2 & 87815 & $9.2{\times}10^{6}$ & 0.608 & 0.98 & 0.628 & 0.638 \\
 & task-\earp{} & 131.4 & 420.8 & 3717 & $9.9{\times}10^{6}$ & 0.510 & 1.05 & 0.599 & 0.682 \\
 & equiv-$\earp_2$ & 56.6 & 448.3 & 87815 & $8.7{\times}10^{6}$ & 0.679 & 0.92 & 0.688 & 0.670 \\
 & task-$\earp_2$ & 60.6 & 553.5 & \textbf{3710} & $6.6{\times}10^{6}$ & 0.513 & 0.70 & \textbf{0.368} & 0.264 \\
 & equiv-$E$ & 55.7 & 533.5 & 87815 & $8.1{\times}10^{6}$ & 0.805 & 0.86 & 0.777 & 0.728 \\
 & task-$E$ & \textbf{46.5} & 566.5 & \textbf{3710} & $\mathbf{5.9{\times}10^{6}}$ & 0.622 & \textbf{0.63} & 0.399 & \textbf{0.252} \\
\bottomrule
\end{tabular*}

\caption{Best metric values obtained in the MatMul optimizations: each cell is the minimum with respect to the column metric over all valid designs over the three repetitions, so values in a row may come from different designs (column minima in bold).
Area in $\mu m^2$, period in ps, energy in fJ; relative columns are vs.\ the start ($1.0$, lower is better).}
\label{tab:energyruns}
\end{table}

\section{Data-movement-directed optimization on MatMul}
\label{sec:kdial}

The energy measurements in the previous sections consider the circuit but not the memories it accesses, which are owned by the testbench.
In many systems, memory access energy can dominate computation; for example, DRAM accesses can cost orders of magnitude more energy than the arithmetic they feed~\cite{horowitz, sze2017efficient}.
The movement-weighted cost \marp (Section~\ref{sec:metrics}) scores this data movement through the testbench-counted movement total, with the exponent $\alpha$ standing in for how expensive an access is relative to the circuit.
Although our $16^3$ MatMul is relatively small and has modest memory traffic, it provides a controlled setting for studying this computation–data-movement trade-off.

\begin{figure}[H]
  \centering
  \includegraphics[width=\linewidth]{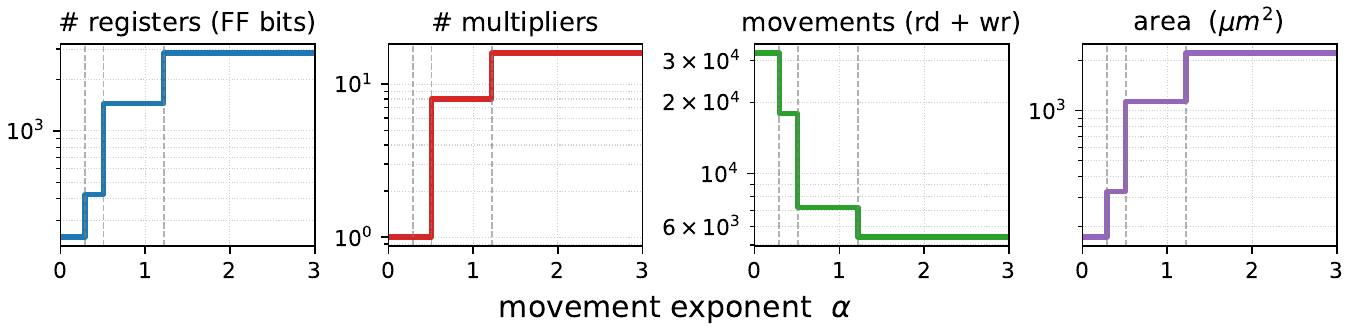}
  \caption{Logic statistics of the $\marp_\alpha$-optimal design vs.\ $\alpha$.}
  \label{fig:kdial-stats}
\end{figure}

We analyze the designs produced by three task-level MatMul runs, optimized for \arp, $\marp_1$, and $\marp_2$ respectively.
Each design is reevaluated under $\marp_\alpha$ as $\alpha$ varies, and the lowest-cost sampled design is selected at each value of $\alpha$.
The selected designs form four architectural regimes (Table~\ref{tab:kdial}).
Figure~\ref{fig:kdial-stats} shows how their hardware resources change with $\alpha$.

\begin{table}[h]
\centering\small
\begin{tabular}{lllrrr}
\toprule
$\alpha$ range & optimal architecture & buffered operands & FF bits & mult. & movements \\
\midrule
$[0,0.29)$    & single MAC             & one row       &   239 &  1 & 32.3k \\
$[0.29,0.51)$ & single MAC + buffering & two rows      &   423 &  1 & 17.9k \\
$[0.51,1.22)$ & 8-lane column tile     & 8-column tile & 1,438 &  8 &  7.2k \\
$[1.22,3]$    & 16-lane full array     & full matrix   & 2,847 & 16 &  5.4k \\
\bottomrule
\end{tabular}
\caption{MatMul: the $\marp_\alpha$-optimal design as a function of the movement
exponent $\alpha$.}
\label{tab:kdial}
\end{table}


The architectural progression begins with reuse.
As $\alpha$ increases, the selected design first adds operand buffering while retaining a single MAC.
Greater emphasis on memory traffic then favors an 8-lane tile and ultimately a fully buffered array.
The winners of the three runs align with this progression. Under the \arp objective the agent produced a single-MAC design, under $\marp_1$ the tile, and under $\marp_2$ the fully buffered array.
This progression is consistent with prior accelerator DSE results emphasizing memory-resource allocation as a key architectural dimension~\cite{interstellar}, and emerges here without an architectural template.

The movement exponent thus acts as a dial from compute-centric to reuse-centric accelerator organizations.
Every regime beyond the first changes the schedule or access pattern and is therefore admissible only under task-level verification.

\section{Validation}
\label{sec:validation}

During the agentic optimization loop, correctness is evaluated by simulation over each benchmark's finite workload (Table~\ref{tab:benchmarks}), where both tracks must reproduce the golden outputs and the equivalence track must additionally match the starting design's I/O trace cycle by cycle.
These checks combine directed corner cases with randomized stimuli, but they do not establish correctness beyond the tested workload.
We therefore re-validate every per-run best post hoc against a second, independent testbench per benchmark, with more than one million stimuli each and reference outputs captured from the upstream implementations or computed by exact behavioral models.
All reported winners pass, while the sweep caught two failing non-reported qr designs, which were excluded from the best-of selection.
Complete assurance would still require formal verification, which becomes impractical for large designs and extensive restructures.
One option is to treat the winning design as a blueprint, which a designer then reimplements under a traditional, fully verified methodology.
Even without absolute guarantees, both tracks operate under the same limitation, and because the workload and checks are held constant, the relative difference between the tracks remains a controlled measurement.

\section{Conclusion}
In an RTL optimization loop, different verification contracts can be used to check the designs produced by the agent.
Logical equivalence requires cycle-by-cycle agreement with a reference design's I/O behavior.
The less restrictive task-level contract additionally allows changes to scheduling, memory-access order, and architecture.
In our experiments, the agent improves every starting design across the six benchmarks under both contracts.
However, task-level optimization achieves the lowest area--runtime product (\arp) in every case, reaching $0.18$ to $0.63$ of the starting value compared with only $0.38$ to $0.77$ under equivalence.
The open-weights replication reproduces this ordering on all six benchmarks, although with smaller absolute gains.
All reported winners pass an independent final validation on extensive testbenches.

The verification contract determines which designs are reachable, while the optimization objective determines which of those designs the search favors.
In the MatMul case study, optimizing area--runtime product led to a design that reduced cycles through additional parallel multiply--accumulate hardware but consumed more energy, a pattern also seen in the ALU winner.
On the other hand, optimizing energy-directed objectives produces lower-energy designs.
For example, the agent reduced switching activity by ordering the operand stream so that only one multiplier input changed per cycle.

When schedule changes are acceptable, designs should be optimized and verified under a task-level contract using a workload-aware objective.
Such schedule changes are often acceptable at the system level because many blocks transfer data through memories, queues, or handshakes, where only the delivered values matter.
Equivalence remains appropriate when cycle-accurate interface behavior is part of the specification.

\clearpage

\bibliographystyle{unsrtnat}
\bibliography{references}

\clearpage
\appendix

\section{Measured energy of the open-weights replication}
\label{sec:apx-glm-energy}

\begin{figure}[h]
  \centering
  \includegraphics[width=0.72\linewidth]{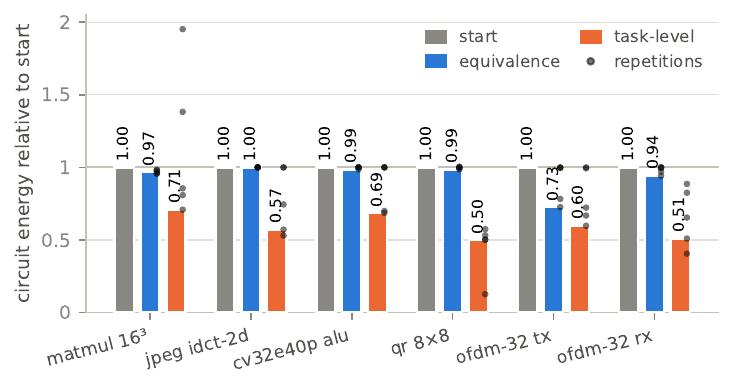}
  \caption{Measured circuit energy of the GLM~5.2 \arp{} winners relative to the recast start ($1.0$ = start, lower is better).}
  \label{fig:energy-glm}
\end{figure}

Figure~\ref{fig:energy-glm} repeats the energy measurement of Figure~\ref{fig:energy-main} for the GLM~5.2 replication.
Bars show the energy of each cell's reported winner, the best-\arp{} repetition of five, and the dots show the energies of the best-\arp{} designs of the individual repetitions.
The proprietary model's pattern does not directly reproduce for the reported winners.
All task-level winners cut energy, including MatMul and the ALU, whose proprietary-model winners increase it.
For MatMul the increase appears only in the repetition spread (see also Figure~\ref{fig:energy-matmul}).
One hypothesis is that the lower reasoning capability of the open-weights model, also visible in its weaker \arp{} results (Figure~\ref{fig:adp}), keeps its winners at shallower cuts that do not require energy-costly parallel hardware.

\section{Winner designs and repetition statistics for the MatMul energy objectives}
\label{sec:apx-reps}

Table~\ref{tab:energyruns-winners} reports the winner design of each MatMul objective: the valid design that minimizes the in-loop optimization objective across its three repetitions.
Unlike in Table~\ref{tab:energyruns}, each row describes one coherent design, so the numbers in the same row show what that single design pays in the other metrics.

\begin{table}[h]
\centering\small
\setlength{\tabcolsep}{4pt}%
\begin{tabular*}{\textwidth}{@{\extracolsep{\fill}}cl rrrr@{\hspace{1.2em}\extracolsep{\fill}}rrrr}
\toprule
 & & \multicolumn{4}{c}{measured} & \multicolumn{4}{c@{}}{relative to start} \\
\cmidrule(lr){3-6} \cmidrule(l){7-10}
 & optimization & area & period & cycles & energy & \arp{} & E & \earp{} & $\earp_2$ \\
\midrule
 & start & 64.2 & 693.4 & 87815 & $9.4{\times}10^{6}$ & 1.000 & 1.00 & 1.000 & 1.000 \\
\arrayrulecolor{black!30}\midrule[0.15pt]\arrayrulecolor{black}
\multirow{2}{*}{\shortstack[c]{\arp-\\directed}} & equiv-\arp{} & 59.7 & \textbf{413.7} & 87815 & $1.0{\times}10^{7}$ & 0.555 & 1.06 & 0.589 & 0.625 \\
 & task-\arp{} & 262.2 & 428.5 & 16198 & $1.3{\times}10^{7}$ & \textbf{0.466} & 1.38 & 0.643 & 0.889 \\
\arrayrulecolor{black!30}\midrule[0.15pt]\arrayrulecolor{black}
\multirow{6}{*}{\shortstack[c]{energy-\\directed}} & equiv-\earp{} & 57.8 & 468.8 & 87815 & $9.7{\times}10^{6}$ & 0.608 & 1.03 & 0.628 & 0.649 \\
 & task-\earp{} & 218.9 & 581.4 & \textbf{16184} & $1.1{\times}10^{7}$ & 0.527 & 1.14 & 0.599 & 0.682 \\
 & equiv-$\earp_2$ & 63.2 & 513.4 & 87815 & $9.0{\times}10^{6}$ & 0.728 & 0.96 & 0.698 & 0.670 \\
 & task-$\earp_2$ & 102.6 & 681.1 & 28700 & $6.7{\times}10^{6}$ & 0.513 & 0.72 & \textbf{0.368} & 0.264 \\
 & equiv-$E$ & 56.8 & 800.9 & 87815 & $8.1{\times}10^{6}$ & 1.022 & 0.86 & 0.882 & 0.760 \\
 & task-$E$ & \textbf{46.5} & 927.2 & 57365 & $\mathbf{5.9{\times}10^{6}}$ & 0.633 & \textbf{0.63} & 0.399 & \textbf{0.252} \\
\bottomrule
\end{tabular*}

\caption{Winner designs of the MatMul objectives: each row is the design minimizing the in-loop optimization objective across its three repetitions, so all values in a row are from the same design (column minima in bold).
Area in $\mu m^2$, period in ps, energy in fJ; relative columns are vs.\ the start ($1.0$, lower is better).}
\label{tab:energyruns-winners}
\end{table}

\newpage 
Table~\ref{tab:energyruns-meanstd} complements the best-of-three winners of Table~\ref{tab:energyruns-winners} with statistics over the individual repetitions. Each cell aggregates the three per-run bests and reports their mean and sample standard deviation. The pure-energy objective consistently reduces energy the most ($0.67 \pm 0.04$ of the start on the task-level track). The task-level $\earp_2$ objective comes close ($0.72 \pm 0.01$) with a better \arp. The \earp{} objective does not reduce energy on average ($1.19 \pm 0.07$ on the task-level track).

\begin{table}[h]
\centering\small
\setlength{\tabcolsep}{2.5pt}%
\begin{tabular*}{\textwidth}{@{\extracolsep{\fill}}l rrrr@{\hspace{0.9em}\extracolsep{\fill}}rrrr}
\toprule
 & \multicolumn{4}{c}{measured} & \multicolumn{4}{c@{}}{relative to start} \\
\cmidrule(lr){2-5} \cmidrule(l){6-9}
optimization & area & period & cycles & energy & \arp{} & E & \earp{} & $\earp_2$ \\
\midrule
equiv-\arp{} & 68{\scriptsize$\pm$8} & \textbf{407}{\scriptsize$\pm$61} & 87815{\scriptsize$\pm$0} & $11.3{\scriptstyle\pm1.1}{\times}10^{6}$ & 0.62{\scriptsize$\pm$0.09} & 1.20{\scriptsize$\pm$0.12} & 0.74{\scriptsize$\pm$0.16} & 0.90{\scriptsize$\pm$0.26} \\
task-\arp{} & 263{\scriptsize$\pm$33} & 469{\scriptsize$\pm$78} & \textbf{16177}{\scriptsize$\pm$19} & $13.0{\scriptstyle\pm1.6}{\times}10^{6}$ & \textbf{0.50}{\scriptsize$\pm$0.03} & 1.39{\scriptsize$\pm$0.17} & 0.70{\scriptsize$\pm$0.09} & 0.98{\scriptsize$\pm$0.23} \\
\arrayrulecolor{black!30}\midrule[0.15pt]\arrayrulecolor{black}
equiv-\earp{} & 63{\scriptsize$\pm$6} & 438{\scriptsize$\pm$35} & 87815{\scriptsize$\pm$0} & $10.2{\scriptstyle\pm1.0}{\times}10^{6}$ & 0.62{\scriptsize$\pm$0.01} & 1.09{\scriptsize$\pm$0.11} & 0.67{\scriptsize$\pm$0.08} & 0.74{\scriptsize$\pm$0.16} \\
task-\earp{} & 205{\scriptsize$\pm$46} & 583{\scriptsize$\pm$26} & 20949{\scriptsize$\pm$8265} & $11.1{\scriptstyle\pm0.6}{\times}10^{6}$ & 0.60{\scriptsize$\pm$0.07} & 1.19{\scriptsize$\pm$0.07} & 0.72{\scriptsize$\pm$0.10} & 0.85{\scriptsize$\pm$0.15} \\
\arrayrulecolor{black!30}\midrule[0.15pt]\arrayrulecolor{black}
equiv-$\earp_2$ & 60{\scriptsize$\pm$3} & 624{\scriptsize$\pm$96} & 87815{\scriptsize$\pm$0} & $8.8{\scriptstyle\pm0.2}{\times}10^{6}$ & 0.83{\scriptsize$\pm$0.09} & 0.94{\scriptsize$\pm$0.02} & 0.78{\scriptsize$\pm$0.07} & 0.73{\scriptsize$\pm$0.06} \\
task-$\earp_2$ & 87{\scriptsize$\pm$14} & 729{\scriptsize$\pm$46} & 38845{\scriptsize$\pm$8831} & $6.8{\scriptstyle\pm0.1}{\times}10^{6}$ & 0.62{\scriptsize$\pm$0.10} & 0.72{\scriptsize$\pm$0.01} & \textbf{0.45}{\scriptsize$\pm$0.08} & 0.32{\scriptsize$\pm$0.06} \\
\arrayrulecolor{black!30}\midrule[0.15pt]\arrayrulecolor{black}
equiv-$E$ & 58{\scriptsize$\pm$1} & 778{\scriptsize$\pm$55} & 87815{\scriptsize$\pm$0} & $8.3{\scriptstyle\pm0.2}{\times}10^{6}$ & 1.01{\scriptsize$\pm$0.06} & 0.88{\scriptsize$\pm$0.02} & 0.90{\scriptsize$\pm$0.05} & 0.79{\scriptsize$\pm$0.06} \\
task-$E$ & \textbf{57}{\scriptsize$\pm$9} & 845{\scriptsize$\pm$72} & 57360{\scriptsize$\pm$4} & $\mathbf{6.3}{\scriptstyle\pm0.4}{\times}10^{6}$ & 0.70{\scriptsize$\pm$0.06} & \textbf{0.67}{\scriptsize$\pm$0.04} & 0.47{\scriptsize$\pm$0.06} & \textbf{0.32}{\scriptsize$\pm$0.06} \\
\bottomrule
\end{tabular*}

\caption{Statistics of the MatMul runs: mean $\pm$ sample standard deviation over three repetitions (column minima of the means in bold). Area in $\mu m^2$, period in ps, energy in fJ; relative columns are vs.\ the start ($1.0$, lower is better).}
\label{tab:energyruns-meanstd}
\end{table}

\section{Independence from the RTL representation}
\label{sec:apx-verilog}


The main study uses Spire as the RTL representation that the agent reads and edits.
To check that the comparison of the two verification contracts does not depend on this choice, we repeat the \arp experiment of Section~\ref{sec:results-adp} with Verilog starting designs.
They are recast from the upstream Verilog by adapting to the study's interfaces.
Testbenches, workloads, model, and step budget are unchanged, and the agent edits Verilog directly.
Its system prompt omits the Spire documentation and design examples.
Spire's in-source synthesis-optimization decorators (ABC synthesis, arithmetic-operator selection) are not enabled, and no reported design uses them, so every gain comes from RTL changes under the same synthesis flow.

Table~\ref{tab:verilog} reports the best of three repetitions per cell after the validation described in Section~\ref{sec:validation}. This validation step excluded two of the 36 Verilog per-run bests.
On all six benchmarks, both tracks improve on the start, and the task-level track achieves the lowest \arp. This is the same behavior as with Spire, the study's main language  (Section~\ref{sec:results-adp}).
Relative to the respective start, the gains are of comparable size.
Spire reaches the lower relative \arp in eight of the twelve cells, Verilog in four.

\begin{table}[h]
\centering\footnotesize\setlength{\tabcolsep}{4pt}
\begin{tabular*}{\linewidth}{@{\extracolsep{\fill}}lrrrrrr}
\toprule
 & \multicolumn{3}{c}{Spire$^{\ast}$} & \multicolumn{3}{c}{Verilog} \\
\cmidrule(lr){2-4}\cmidrule(lr){5-7}
 & start \arp & equiv.\ rel. & task rel. & start \arp & equiv.\ rel. & task rel. \\
\midrule
MatMul $16^3$ & $3.91{\times}10^{9\phantom{1}}$ & $0.55$ {\scriptsize$0.62{\pm}0.09$} & $\mathbf{0.47}$ {\scriptsize$0.50{\pm}0.03$} & $4.03{\times}10^{9\phantom{1}}$ & $0.59$ {\scriptsize$0.59{\pm}0.01$} & $\mathbf{0.36}$ {\scriptsize$0.50{\pm}0.13$} \\
jpeg idct-2d & $5.14{\times}10^{11}$ & $0.51$ {\scriptsize$0.55{\pm}0.05$} & $\mathbf{0.20}$ {\scriptsize$0.21{\pm}0.01$} & $5.00{\times}10^{11}$ & $0.60$ {\scriptsize$0.70{\pm}0.09$} & $\mathbf{0.17}$ {\scriptsize$0.21{\pm}0.04$} \\
cv32e40p alu & $5.36{\times}10^{10}$ & $0.77$ {\scriptsize$0.80{\pm}0.03$} & $\mathbf{0.63}$ {\scriptsize$0.65{\pm}0.02$} & $5.41{\times}10^{10}$ & $0.78$ {\scriptsize$0.79{\pm}0.02\rlap{$^{\dagger}$}$} & $\mathbf{0.65}$ {\scriptsize$0.69{\pm}0.03$} \\
qr $8{\times}8$ & $1.60{\times}10^{11}$ & $0.47$ {\scriptsize$0.48{\pm}0.01\rlap{$^{\dagger}$}$} & $\mathbf{0.18}$ {\scriptsize$0.19{\pm}0.02\rlap{$^{\dagger}$}$} & $1.58{\times}10^{11}$ & $0.51$ {\scriptsize$0.52{\pm}0.01$} & $\mathbf{0.28}$ {\scriptsize$0.30{\pm}0.02\rlap{$^{\dagger}$}$} \\
ofdm-32 tx & $2.20{\times}10^{10}$ & $0.45$ {\scriptsize$0.49{\pm}0.05$} & $\mathbf{0.28}$ {\scriptsize$0.31{\pm}0.03$} & $2.52{\times}10^{10}$ & $0.49$ {\scriptsize$0.51{\pm}0.04$} & $\mathbf{0.20}$ {\scriptsize$0.26{\pm}0.06$} \\
ofdm-32 rx & $1.92{\times}10^{10}$ & $0.38$ {\scriptsize$0.47{\pm}0.11$} & $\mathbf{0.18}$ {\scriptsize$0.28{\pm}0.17$} & $2.03{\times}10^{10}$ & $0.33$ {\scriptsize$0.42{\pm}0.08$} & $\mathbf{0.22}$ {\scriptsize$0.24{\pm}0.01$} \\
\bottomrule
\end{tabular*}

\caption{\arp by track for Spire (Table~\ref{tab:adp}) and Verilog, three repetitions per cell: the best and, in small type, the mean $\pm$ standard deviation over the repetitions that pass the validation of Section~\ref{sec:validation} ($^{\dagger}$two of the three).
Start \arp in $\mu m^2\cdot\text{cycles}\cdot\text{ps}$; relative columns are vs.\ the start of the same HDL ($1.0$, lower is better). $^{\ast}$Spire runs without the ABC and arithmetic decorators.}
\label{tab:verilog}
\end{table}

\end{document}